\documentclass[11pt,a4paper]{article}

\usepackage[T1]{fontenc}
\usepackage{newtxtext,newtxmath}

\usepackage{microtype}
\usepackage[american]{babel}
\usepackage{csquotes}
\usepackage[
    backend=biber,
    style=apa,
    natbib=true
]{biblatex}

\usepackage{enumitem}
\usepackage{placeins}
\usepackage{graphicx}
\usepackage{float}
\usepackage{caption}
\usepackage{setspace}

\usepackage{amsmath}
\usepackage{longtable}
\usepackage{array}
\usepackage{multirow}
\usepackage[table]{xcolor}

\newcolumntype{C}[1]{>{\centering\arraybackslash}p{#1}}
\newcolumntype{L}[1]{>{\raggedright\arraybackslash}p{#1}}

\usepackage{subcaption}

\usepackage[margin=1in]{geometry}

\usepackage{authblk}

\definecolor{caslink}{RGB}{47,79,79}

\usepackage{hyperref}
\hypersetup{
    colorlinks=true,
    linkcolor=caslink,
    citecolor=caslink,
    urlcolor=caslink
}

\title{A person-centred approach to human--agent collaboration: User heterogeneity and the role of partner identity}

\author[1]{Jianan Zhou\thanks{
\textbf{Correspondence:} Correspondence concerning this article should be addressed to Jianan Zhou, Dyson School of Design Engineering, Imperial College London, London, UK. Emails: jianan.zhou22@imperial.ac.uk; zjnnnjz@gmail.com.
}}

\author[2]{Ranya Aloufi}
\author[1]{David Boyle}
\author[1]{Talya Porat}
\author[1]{Nejra van Zalk}

\affil[1]{Dyson School of Design Engineering, Imperial College London, London, UK}
\affil[2]{Applied College, Taibah University, Medina, Saudi Arabia}

\date{}

\begin{document}

\maketitle

\begin{abstract}
Human--agent collaboration is not experienced uniformly across users, yet this heterogeneity is often obscured by variable-centred analyses that focus on population-level relationships and provide limited insight into how multiple user characteristics combine within individuals. This study employed Latent Profile Analysis (LPA), a person-centred approach, to identify distinct profiles based on AI-related orientation and collaborative disposition (\textit{N} = 241). Four profiles were identified: \textit{AI-cautious, modestly collaborative}; \textit{AI-receptive, collaborative}; \textit{AI-engaged, collaborative}; \textit{AI-enthusiastic, highly collaborative}. The study investigated how these profiles manifested in collaboration with an LLM-powered chatbot, presented as a transparently disclosed AI partner or as a purported human partner, in the NASA Moon Survival Task. Specifically, the study examined whether these profiles were associated with functional, experiential, and social-relational dimensions of collaboration, and whether these associations varied by partner identity (AI vs. human). Results showed that profile differences emerged in subjective collaboration experience but not objective collaboration outcome. Stronger differences were observed in partner perceptions, with differences in perceived warmth, trust, and closeness amplified when the partner was identified as AI. This study demonstrates the value of person-centred approaches for understanding user heterogeneity in human--agent interaction and offers implications for the inclusive design of AI collaborators.
\end{abstract}


\setstretch{1.2}

\section{Introduction}
Recent advances in generative AI have substantially expanded the capabilities of artificial agents, enabling them to function as collaborative partners across professional and everyday settings, from medicine, finance, and scientific research to education, day-to-day assistance, and leisure activities \parencite{peykani_versatility_2026, vaccaro_when_2024, zou_llm-based_2026}. Research seeking to explain variation in human--agent collaboration has often focused on agent-side factors, such as agent capabilities and human-like social cues \parencite[e.g.,][]{hauptman_adapting_2024, roesler_meta-analysis_2021, klein_effects_2025, glikson_human_2020}. These factors are important, but they provide only part of the explanation. Understanding for whom and under what conditions human--agent collaboration varies is necessary for a more complete account of this emerging form of collaboration. Users bring varying prior experiences, attitudes, and dispositional tendencies to their interactions with artificial agents \parencite{riedl_is_2022, nourani_user_2024, rosen_previous_2024}.

Moreover, user characteristics do not exist independently within individuals. An individual may, for example, use AI frequently while remaining cautious towards it, possess substantial AI knowledge despite sceptical attitudes, or work with AI assistance yet differ in their general tendency to collaborate. Examining individual characteristics separately could overlook meaningful patterns arising from their co-occurrence \parencite{howard_variable-centered_2018}. This perspective aligns with the holistic-interactionistic paradigm, which conceptualises the individual as an organised whole whose functioning cannot be fully understood through isolated variables alone \parencite{magnusson_holistic-interactionistic_2001, bergman_person-oriented_2014}. User heterogeneity may thus lie not only in levels of individual characteristics, but also in how multiple characteristics are configured within the same individual.

Person-centred analytic approaches provide a means to examine such configurations of characteristics within individuals. Whereas variable-centred approaches focus on relationships among variables across individuals, person-centred approaches focus on patterns of characteristics and seek to identify subgroups of individuals showing similar configurations \parencite{howard_variable-centered_2018}. Latent profile analysis (LPA) is a model-based person-centred approach that identifies distinct profiles (i.e., subgroups) within a sample based on similar patterns across a set of indicators \parencite{masyn_latent_2013, nylund_latent_2007}. LPA can complement variable-centred analyses by revealing whether individual characteristics that may show separate associations at the population level combine into meaningful patterns within particular user profiles. Although emerging research has applied LPA to examine user heterogeneity in human--agent interaction, existing applications have predominantly been conducted in survey contexts, leaving unclear how identified profiles manifest in actual interaction.

Accordingly, the current study employed LPA to investigate user heterogeneity in human--agent collaboration. Participants collaborated with an LLM-powered partner presented either as an AI or as a purported human partner on the NASA Moon Survival Task \parencite{hall_effects_1970}, with the partner's task roles and underlying capabilities matched between conditions. Distinct user profiles were explored based on AI-related orientation and collaborative disposition. AI-related orientation included positive and negative attitudes towards AI, AI knowledge, LLM usage frequency and satisfaction, while collaborative disposition captured users' general tendencies towards teamwork and collaboration. The identified profiles were further characterised in relation to broader dispositional and demographic differences. 

The study then investigated how user profiles were associated with different dimensions of collaboration and whether these associations varied by partner identity (AI vs. human). The functional dimension was represented by collaboration outcome, the experiential dimension by subjective collaboration experience, and the social-relational dimension by perceptions of the partner, including perceived warmth, trust, and perceived closeness. As technological advances enable artificial agents to approximate human behaviour and interaction more closely, especially in online settings, partner identity may become a salient basis for distinguishing otherwise behaviourally similar partners \parencite{nightingale_ai-synthesized_2022, ivory_human_2026, seaborn_social_2025}. This is particularly relevant for profiles partly defined by AI-related orientation, as their responses may vary depending on whether the same collaborative partner is identified as AI or human. Partner identity may therefore serve as an important boundary condition shaping how profile differences manifest in collaboration. Overall, this study addressed two research questions:
\begin{itemize}[nosep, topsep=2pt, itemsep=0pt, parsep=0pt]
    \item \textbf{RQ1:} Can distinct user profiles be identified based on AI-related orientation and collaborative disposition?
    \item \textbf{RQ2:} Are user profiles associated with collaboration outcome, subjective collaboration experience, and perceptions of the partner, and do these associations vary by partner identity?
\end{itemize}

\section{Related work}
\subsection{Latent profile analysis in human--agent interaction}
LPA offers several methodological advantages for identifying user heterogeneity. It allows latent profiles to emerge from observed patterns in the data without requiring a pre-specified structure, which is useful when prior evidence is limited \parencite{spurk_latent_2020}. Compared with traditional clustering techniques such as k-means and hierarchical clustering, methodological work suggests that model-based approaches can yield more accurate classifications, particularly under moderate profile separation \parencite{sinha_practitioners_2021, dalmaijer_statistical_2022}. LPA also quantifies classification uncertainty through posterior probabilities, and enables alternative profile solutions to be compared using statistical criteria alongside parsimony and substantive interpretability \parencite{goller_primer_2022}. Therefore, LPA can complement variable-centred analyses in human--agent interaction while providing a transparent and reproducible approach to profile identification.

Emerging literature has employed LPA to examine user heterogeneity in human--agent interaction. For example, three user profiles based on personality traits were identified, differing in self-reported trust in Alexa \parencite{muller_chatbot_2019}. Similarly, three distinct profiles based on perceived humanness of conversational AI were associated with different dimensions of trust \parencite{hu_dual_2021}. Recent studies have extended this work to attitudes towards and use of AI more broadly. Three profiles of university students' attitudes towards ChatGPT were identified: Positive Embracers, Cautious Rational Optimism, and Complex Attitudinal Profile \parencite{zhang_university_2024}, while attitudes towards AI among middle-aged and older adults were characterised by Enthusiast, Skeptic, and Indecisive profiles \parencite{shum_perils_2024}. In workplace contexts, four profiles of chatbot users were identified based on perceived usability and usefulness, concerns about chatbot use, and occupational self-efficacy: Casual Users, Hesitant Adopters, Assured Enthusiasts, and Tech-Averse Sceptics \parencite{sanseverino_profiles_2026}. Four profiles of AI collaboration orientations were also distinguished among marketing decision-makers, ranging from AI Trailblazers who viewed AI as a strategic partner to AI Skeptics who expressed greater concerns about control and transparency \parencite{leszczynski_managerial_2026}.

These studies demonstrate the value of LPA for identifying meaningful heterogeneity in AI-related user characteristics. However, existing applications have predominantly been conducted in survey contexts and have not explored how different user profiles manifest in actual human--agent interaction. Therefore, although the constructs examined are relevant to human--agent collaboration, such as AI usage, trust, and collaboration orientations, it remains unclear how these profiles are reflected in collaboration with an artificial agent.

\subsection{AI-related orientation and collaborative disposition}
AI-related orientation represents a key domain of indicators for identifying user heterogeneity in human--agent interaction. Users may differ not only in their evaluative stance towards AI, but also in their knowledge of the technology and the extent and quality of their prior experience with it. In this study, AI-related orientation was operationalised as comprising positive and negative attitudes towards AI, AI knowledge, LLM usage frequency, and LLM usage satisfaction, capturing complementary attitudinal, cognitive, and experiential characteristics that users may bring to interaction with artificial agents. Usage experience was considered specifically in relation to LLMs, as these models have become an increasingly common way for users to encounter AI in daily life \parencite{angrisani_gaps_2026, scherr_explaining_2025}. Existing variable-centred research suggests that these characteristics may shape how users evaluate and respond to AI systems. Attitudes towards AI have been linked to outcomes such as trust, acceptance, and willingness to engage with AI \parencite{boda_attitudes_2026, cvetkovic_user_2026, lim_effect_2024, kelly_what_2023}. AI knowledge and familiarity have also been associated with users' responses to AI \parencite{klein-avraham_measuring_2026, orban_trust_2025, magalhaes_transparency_2026}. Moreover, prior engagement with AI can shape subsequent responses: repeated use can build familiarity and calibrate expectations \parencite{huang_talking_2026, elson_familiarity_2026}, while satisfaction with prior experience may influence trust and willingness to rely on AI \parencite{montag_introduction_2025, klingbeil_trust_2024, pitts_students_2025}. 

More directly relevant to human--agent collaboration, negative attitudes towards AI have been associated with lower acceptance of AI advice and poorer task performance \parencite{glienke_working_2023}, while favourable attitudes have been associated with greater acceptance of erroneous AI suggestions \parencite{beck_bias_2026}. In contrast, other studies have found no significant associations between attitudes towards AI and responses such as reciprocity or reliance on AI advice \parencite{upadhyaya_bot_2023, kornowicz_algorithm_2025}. Findings concerning other characteristics, such as AI knowledge and prior usage, have likewise been inconsistent across studies and outcomes \parencite[e.g.,][]{boob-engel_is_2025, leichtmann_effects_2023, horowitz_bending_2024, greiner_incentives_2026}. This mixed evidence suggests that associations between individual AI-related characteristics and human--agent collaboration may be more complex than isolated variable-specific effects imply. One possibility is that these characteristics co-occur in different configurations, such that the relevance of any one characteristic depends partly on the broader configuration in which it occurs. This is consistent with prior LPA research identifying distinct profiles based on user characteristics such as attitudes, perceptions, and patterns of AI use, rather than treating users as varying along a single continuum \parencite{stojanov_university_2024, shi_empowering_2025}.

Collaborative disposition represents a further source of user heterogeneity relevant to human--agent collaboration, reflecting a general tendency to value and engage in collaborative activity. Meta-analytic evidence from human teams has linked team orientation to teamwork processes and performance \parencite{kilcullen_does_2023}. Collaboration-related tendencies may also matter in human--agent collaboration, with greater psychological collectivism associated with more favourable perceptions of agent advisors \parencite{bendell_teamwork_2023}. Individuals may hold similar orientations towards AI yet differ in their general inclination to collaborate. Including collaborative disposition alongside AI-related orientation allows this study to capture heterogeneity in both how users approach AI and how they approach collaboration itself. From a person-centred perspective, these characteristics may combine in different ways across individuals, providing a basis for identifying distinct user profiles.

\subsection{Collaboration and the role of partner identity}
Literature on teamwork has conceptualised collaboration effectiveness as multidimensional, encompassing not only task-related outputs but also experiential and interpersonal evaluations \parencite{cohen_what_1997, wageman_changing_2012, kozlowski_enhancing_2006}. In this study, collaboration was examined in terms of how participants incorporated the partner's contribution, how the collaboration was experienced, and how the partner was socially evaluated. Specifically, distinct profiles based on AI-related orientation and collaborative disposition were examined in relation to objective collaboration outcome, subjective collaboration experience, and perceptions of the partner, including perceived warmth, trust, and perceived closeness. These measures represented functional, experiential, and social-relational dimensions of collaboration. Examining them separately is important because user heterogeneity may not manifest uniformly across them: different configurations of user characteristics may have limited influence on some dimensions while shaping others.

Partner identity may serve as an important boundary condition shaping how user heterogeneity manifests in human--agent collaboration. As AI-related orientation forms part of the profile structure, profile differences in collaboration may vary according to whether the collaborative partner is identified as AI or as human. By contrast, collaborative disposition may affect responses to collaboration more generally, irrespective of partner identity. Examining partner identity (AI vs. human; i.e., partners assigned different identities but otherwise matched in task roles and underlying capabilities) can thus help distinguish whether profile differences are more contingent on the partner being identified as AI or reflect more general collaborative or interpersonal tendencies. Recent meta-analytic work found comparable objective task performance and interaction experiences with performance-matched agent vs. human partners. However, agent disadvantages emerged in social perceptions, with individuals attributing less agency and responsibility to agents and perceiving them as less competent, likeable, and socially present \parencite{zhou_systematic_2026}. This work also documented marked heterogeneity in interaction experiences and social perceptions \parencite{zhou_systematic_2026}, highlighting the need to consider additional sources of variation beyond average effects. Partner identity may interact with user characteristics to shape individual responses, functioning as an interpretive cue through which these characteristics become more or less influential. A person-centred analysis can examine whether different configurations of user characteristics are associated with collaboration similarly across partner identities or whether profile differences become amplified or attenuated when the partner is identified as AI (vs. human).

\subsection{Broader dispositional and demographic characteristics}
Beyond identifying user profiles based on AI-related orientation and collaborative disposition, further characterising these profiles provides insight into whether the observed configurations are embedded in broader individual differences. Because LPA defines profiles using the indicators included in the model, examining external characteristics helps situate the identified profiles beyond the sample-specific patterns in these indicators \parencite{spurk_latent_2020, ferguson_finding_2020}. In this study, the profiles were characterised in relation to broader user dispositions and demographics, including the Big Five personality traits and key demographic characteristics. This helps determine whether the identified profiles are related to relatively stable personality traits and systematic demographic differences.

Among frameworks of human personality, the Big Five is one of the most widely adopted and empirically supported taxonomies \parencite{mccrae_introduction_1992, widiger_introduction_2013}. It comprises five dimensions of personality: extraversion, agreeableness, conscientiousness, neuroticism, and openness to experience, which show cross-cultural applicability, temporal stability, and predictive associations with a range of behaviours and outcomes \parencite{mccrae_universal_2005, bleidorn_personality_2022, ozer_personality_2006, devaraj_research_2008}. Recent research has linked Big Five personality traits to attitudes towards AI, self-reported AI knowledge, and AI usage and satisfaction, though findings vary across traits and studies \parencite[e.g.,][]{klunklin_personality-driven_2026, deng_associations_2026, stein_attitudes_2024, jiang_big_2026}. Extraversion and agreeableness in particular have also been associated with a greater preference for teamwork and more positive attitudes towards it \parencite{stackhouse_homogeneity_2024, chamorro-premuzic_personality_2005, forrester_effects_2010}. These findings suggest that profiles derived from AI-related orientation and collaborative disposition may also differ in Big Five personality traits. 

Personality-based characterisation focuses on relatively stable individual differences, whereas demographic characterisation examines whether identified profiles are systematically patterned across social and population groups. Recent studies have found age differences in AI-related orientation, with younger adults tending to report more favourable attitudes towards AI, greater competency, and more frequent use \parencite{novotny_measuring_2026, angrisani_gaps_2026, naiseh_attitudes_2025}, although current evidence cannot determine cohort effects from developmental change. Sex-related differences have also been reported, with male participants tending to show more favourable attitudes and more frequent use \parencite{novotny_measuring_2026, angrisani_gaps_2026, naiseh_attitudes_2025}. Cross-national research has documented substantial variation in public views of AI, with greater optimism and adoption often reported in emerging than advanced economies \parencite{maslej_artificial_2025, sajadieh_artificial_2026, gillespie_trust_2025}. Within countries, some racial and ethnic minority groups have reported more positive attitudes towards AI and greater perceived benefits from its use \parencite{haimson_ai_2025, modhvadia_how_2025}. Collaborative disposition has likewise shown demographic variation. For example, endorsement of collaboration has varied across students from China, the US, Canada, Korea, and Japan, in descending order \parencite{lu_does_2024}. Female students tend to show a stronger preference for teamwork over independent work than male students \parencite{gajderowicz_is_2023}. Therefore, this study examined whether configurations of AI-related orientation and collaborative disposition were systematically patterned across the population in relation to age, sex, ethnicity, and country of residence.

\section{Methods}
This study reports a secondary, person-centred analysis of data collected in a controlled online experiment on human--agent collaboration \parencite{zhou_human_2026}. The experiment received ethical approval from the institutional research ethics committee. All participants provided digital informed consent prior to participation. This secondary analysis addressed research questions distinct from the primary aims of the experiment; it was not formally preregistered, but was planned and outlined in the ethics application.

\subsection{Task and procedure}
The experiment employed a one-way between-subjects design with two conditions, both involving interaction with an LLM-powered chatbot: (1) \textbf{AI condition:} participants were informed that their collaborative partner was an AI system; and (2) \textbf{human condition:} participants were led to believe that  their collaborative partner was another human participant logged on at the same time, and were unaware that they were interacting with an LLM-powered chatbot. Thus, the condition labels refer to the partner identity presented to participants rather than the actual entity with which they collaborated. This involved using deception and withholding-disclosure strategies validated in previous studies \parencite[e.g.,][]{russo_how_2021, yin_ai_2024, zhou_humans_2024, liu_chatbots_2024}.

The NASA Moon Survival Task \parencite{hall_effects_1970} was employed as the collaborative decision-making task. Participants were asked to imagine that they and their partner were astronauts stranded on the Moon after a hypothetical spacecraft crash and to rank 15 survival items in order of importance. Participants first ranked the items individually and were then randomly assigned to collaborate with either an AI-disclosed or a human-framed partner. During the collaboration, participants engaged in unstructured, text-based interaction to discuss item rankings, exchange reasoning, and seek consensus where possible, although full agreement was not required. After the interaction, participants re-ranked the items individually. Throughout the task, participants were reminded not to use the internet or external sources to search for answers, and the task page displayed a notification if they switched to another tab or window.

\begin{figure}[H]
    \centering
    \includegraphics[width=1\textwidth]{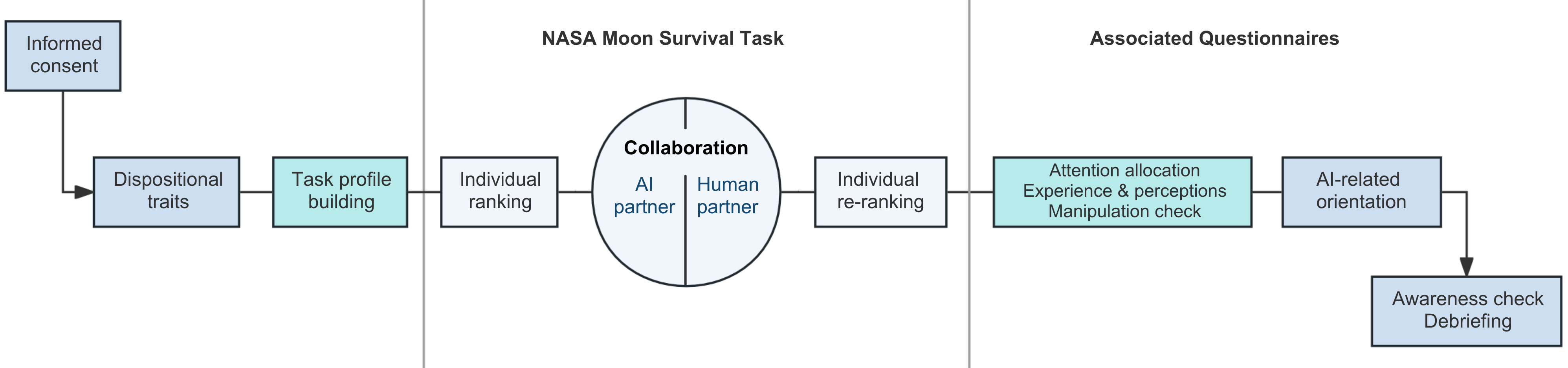}
    \captionsetup{font=footnotesize, width=0.95\textwidth}
    \caption{Experimental procedure}
    \label{fig:procedure}
\end{figure}

Following the Moon Survival Task, participants reported their subjective collaboration experience and perceptions of the partner, followed by a manipulation check assessing whether they accepted the partner's identity as intended. Additionally, participants completed measures of dispositional traits and AI-related orientation. Dispositional traits were measured at the beginning of the experiment to reduce fatigue associated with answering multiple self-report scales after the Moon Survival Task. AI-related orientation was measured at the end to minimise potential demand characteristics. This placement was intended to prevent AI-related constructs from becoming salient prior to the task, particularly given that half of participants were instructed that their partner was human. Fig. \ref{fig:procedure} depicts the experimental procedure.

The chatbots in both conditions were powered by a customised LLM (\textit{GPT-5-chat-latest}) and operated exclusively in text-based interaction mode. Model customisation was achieved through prompt engineering, using system prompts to tailor the model's behaviour towards human-likeness and task alignment. The chatbots were configured to behave like regular participants, exhibiting human-like dialogue acts, reasoning patterns, and imperfections throughout the interaction. Both conditions used matched dialogue structures, task roles, and non-expert knowledge constraints to ensure consistency. The system prompts differed only in identity disclosure (AI vs. human) and in specific instructions required to maintain the assigned identity, including responses to identity-related messages. The chatbot was implemented via a Qualtrics-based frontend connected to a Google Cloud-hosted backend, which communicated with the model through the OpenAI Chat Completions API. Technical details, including the chatbot architecture, model configuration, and system prompts, are provided in Supplementary Section S1.

\subsection{Measures}
\subsubsection{Profile indicators}
\paragraph{AI-related orientation.}
Five aspects of AI-related orientation were measured: positive attitudes towards AI, negative attitudes towards AI, AI knowledge, LLM usage frequency, and LLM usage satisfaction. Specifically, attitudes towards AI were measured using a shortened version of the General Attitudes towards Artificial Intelligence Scale (GAAIS) \parencite{bergdahl_self-determination_2023, schepman_initial_2020}. The positive-attitude subscale captured favourable views of AI (e.g., ``Much of society will benefit from a future full of Artificial Intelligence''), while the negative-attitude subscale captured concerns about AI (e.g., ``I think Artificial Intelligence is dangerous''). Responses were rated on a 7-point scale (1 = \textit{strongly disagree}, 7 = \textit{strongly agree}), and each subscale score was the mean rating of the corresponding items ($\omega$ = 0.88 and 0.87, respectively). AI knowledge was assessed as the mean of two self-report items \parencite{mckee_humans_2023}. Participants rated how knowledgeable they were about AI and LLMs on a 7-point scale (1 = \textit{not at all}, 7 = \textit{extremely}; $\omega$ = 0.79). LLM usage frequency was assessed by asking participants to rate how often they had used LLMs in the past month, either through relevant products or directly via API (0 = \textit{never}, 7 = \textit{many times a day}). Participants with a frequency score of at least 1 (\textit{once a month}) further rated their satisfaction with LLM use on a 7-point scale (1 = \textit{not at all}, 7 = \textit{extremely}) \parencite{lopatovska_talk_2019}.

\paragraph{Collaborative disposition.}
Collaborative disposition was measured using items from the PISA 2015 background questionnaire \parencite{oecd_pisa_2017, kuger_dispositions_2016}. An example item is, ``I prefer working as part of a team to working alone.'' Responses were rated on a 4-point scale (1 = \textit{strongly disagree}, 4 = \textit{strongly agree}), and the score was the mean rating ($\omega$ = 0.86).

\subsubsection{Collaboration-related variables}
\paragraph{Collaboration outcome.}
Collaboration outcome was operationalised as participants' pre--post improvement towards the expert ranking for the Moon Survival Task. Participants' pre- and post-collaboration ranking distances from the expert ranking were computed using the normalised Kendall tau distance \parencite{cicirello_kendall_2020, torre_effect_2019}. A difference-over-sum (DOS) metric was then computed as an index of collaboration outcome:
\[
\mathrm{DOS}_{\mathrm{exp}} =
\frac{
D_K(R_{\mathrm{pre}},R_{\mathrm{exp}}) - D_K(R_{\mathrm{post}},R_{\mathrm{exp}})
}{
D_K(R_{\mathrm{pre}},R_{\mathrm{exp}}) + D_K(R_{\mathrm{post}},R_{\mathrm{exp}})
}
\]
Here, \(R_{\mathrm{exp}}\) is the expert ranking, while \(R_{\mathrm{pre}}\) and \(R_{\mathrm{post}}\) are the participant's pre- and post-collaboration ranking, respectively. \(\mathrm{DOS}_{\mathrm{exp}}\) ranges from -1 to 1, with positive values indicating movement closer to the expert ranking after collaboration and negative values indicating movement away. For one participant, both \(D_K(R_{\mathrm{pre}},R_{\mathrm{exp}})\) and \(D_K(R_{\mathrm{post}},R_{\mathrm{exp}})\) were 0; accordingly, \(\mathrm{DOS}_{\mathrm{exp}}\) was treated as missing, as the participant was perfectly aligned with the expert at both time points, making improvement undefined.

\paragraph{Subjective collaboration experience.}
Subjective collaboration experience was measured using a 6-item scale adapted from prior work \parencite{kim_effect_2018}. A similar adaptation was reported by \textcite{ma_eyedraw_2025}. An example item is, ``My partner and I shared the same focus on the task.'' Responses were rated on a 7-point scale (1 = \textit{strongly disagree}, 7 = \textit{strongly agree}), and the score was the mean rating ($\omega$ = 0.73).

\paragraph{Perceptions of the partner.}
Three aspects of partner perceptions were measured: perceived warmth, trust, and perceived closeness. Perceived warmth of the partner was assessed as the mean of two items \parencite{mckee_humans_2023}. Participants rated how ``warm'' and ``well-intentioned'' they thought their partner was on a 7-point scale (1 = \textit{not at all}, 7 = \textit{extremely}; $\omega$ = 0.81). Trust in the partner was measured using a shortened version of the Multi-Dimensional Measure of Trust scale (MDMT) \parencite{malle_mdmt_2024, malle_multidimensional_2021}. Responses were rated on a 7-point scale (1 = \textit{not at all}, 7 = \textit{extremely}), and the trust score was the mean rating ($\omega$ = 0.91). Perceived closeness with the partner was measured using a continuous version of the Inclusion of Other in the Self scale (IOS) \parencite{aron_inclusion_1992, beranek_continuous_2024}. Participants adjusted the overlap between two circles labelled ``You'' and ``Other'', with greater overlap indicating greater perceived closeness (0 = \textit{no overlap}, 1 = \textit{complete overlap}).

\subsubsection{Profile characterisation variables}
\paragraph{Big Five personality traits.}
Personality traits were measured using the Big Five Inventory-10 (BFI-10) \parencite{rammstedt_measuring_2007} on five dimensions: extraversion, agreeableness, conscientiousness, neuroticism, and openness. Each dimension was assessed as the mean of two items on a 5-point scale (1 = \textit{strongly disagree}, 5 = \textit{strongly agree}), and their $\omega$ coefficients were 0.51, 0.50, 0.74, 0.80, and 0.46. 

\paragraph{Demographics.}
Demographic data included age, sex, ethnicity, and country of residence. Ethnicity was dichotomised as non-White vs. White due to the uneven distribution across ethnic groups. Country of residence was dichotomised as non-WEIRD vs. WEIRD countries (Western, Educated, Industrialised, Rich, and Democratic) \parencite{henrich_weirdest_2010}.

\subsection{Participants}
Participants were recruited from Prolific and were eligible if they were aged 18 or older, reported English as their primary language, and had completed at least a high-school diploma or equivalent. The education criterion was intended to support task comprehension and meaningful engagement with the collaborative decision-making process. Participants with prior experience of the Moon Survival Task were screened out. A total of 299 participants were recruited. Ten participants were removed for apparent use of an external LLM or other tool, insufficient task engagement, or duplicate participation. A further 48 participants were removed for failing the manipulation check: one participant in the AI condition identified their partner as human, and 47 participants in the human condition identified their partner as AI. These participants were excluded from the primary analyses to focus on cases where participants identified their partner as experimentally intended, rather than on the effects of identity framing irrespective of whether that framing was psychologically accepted. 

The final analytic sample comprised 241 participants, with 141 in the AI condition and 100 in the human condition. Participants were aged 19--75 years (\textit{M} = 37.03, \textit{SD} = 11.98), 53.11\% of whom self-identified as female. Nearly half identified as White (49.38\%), followed by Black (34.02\%), Asian (9.13\%), Mixed (5.81\%), and Other (1.66\%). Participants resided in 22 countries, mostly in Western Europe (46.47\%), Africa (30.29\%), and North America (19.92\%); the remainder were in South and Southeast Asia (1.66\%), Central/Eastern Europe (0.83\%), Oceania (0.41\%), and South America (0.41\%). Overall, 66.80\% resided in WEIRD countries and 33.20\% in non-WEIRD countries.

\subsection{Data analysis}
Missing data and outlier treatment were conducted in SPSS v31.0, and inferential analyses were run in R v4.5.1. Missing values for LLM usage satisfaction (9.54\%) were imputed using the expectation--maximisation algorithm. Winsorisation was used to handle outliers (0.41\%--2.07\%) that exceeded the $\pm$ 3 standard deviation (\textit{SD}) threshold in the analytic sample \parencite{andre_outlier_2022}. Descriptive statistics and bivariate correlations were calculated for profile indicators and collaboration-related variables. 

For \textbf{RQ1}, LPA was conducted to classify participants into subgroups based on standardised scores for AI-related orientation and collaborative disposition. Profile selection was based on statistical criteria, parsimony, and substantive interpretability. Following approaches used in prior LPA studies \parencite{zhou_person-oriented_2025, aonso-diego_depression_2024, de_souza_marcovski_latent_2023}, participants were assigned to their most likely user profile after the final profile solution was selected, and subsequent analyses were based on profile membership. To further characterise the user profiles, this study examined whether profile membership was associated with broader dispositional and demographic variables. General linear models (GLMs) were used for continuous variables, and chi-square tests were used for categorical variables. For \textbf{RQ2}, GLMs examined the effects of profile membership, partner identity (AI vs. human), and their interaction on collaboration outcome and subjective collaboration experience; multivariate GLMs examined these effects on perceptions of the partner.

When a significant interaction was identified, simple effects analyses were conducted to examine the pattern of profile effects within each partner-identity condition. Partial eta-squared ($\eta_p^2$), Cramer's $V$, and Hedges' \textit{g} with 95\% confidence interval (CI) were calculated as effect size estimates where appropriate. Model assumptions and multicollinearity were checked. Because homoscedasticity assumptions were not met for some models, heteroscedasticity-robust HC3 standard errors were applied in all univariate GLMs \parencite{long_using_2000}. Where necessary, \textit{p}-values were adjusted using the Benjamini--Hochberg (BH) procedure to control the false discovery rate across multiple comparisons.

Additional analyses were conducted to assess the sensitivity of the profile solution to participant exclusion criteria and missing data treatment. The LPA was repeated using the full sample, including participants who failed the manipulation check (\textit{N} = 289; Supplementary Section S7). The LPA was also repeated after excluding participants with imputed values for LLM usage satisfaction (\textit{N} = 218; Supplementary Section S8).

\section{Results}
Descriptive statistics for key study variables are reported in Table \ref{tab:descriptives}. The overall sample displayed generally favourable attitudes towards AI, with mean positive attitudes towards AI above the scale midpoint and mean negative attitudes towards AI below the midpoint. Participants reported moderate AI knowledge and used LLMs several times per week on average, with moderately high usage satisfaction. Collaborative disposition was also high on average. Regarding collaboration-related variables, participants showed a positive collaboration outcome on average, reported high subjective collaboration experience, and rated their partner highly in warmth and trust, while perceiving moderate closeness with the partner. Bivariate correlations among these variables are reported in Supplementary Table 1.

{\small
\renewcommand{\arraystretch}{1.18}
\setlength{\tabcolsep}{0pt}
\setlength{\LTleft}{0.00\textwidth}
\setlength{\LTright}{0.02\textwidth}

\begin{longtable}{@{}L{0.34\textwidth}@{}C{0.10\textwidth}@{}C{0.10\textwidth}@{}C{0.10\textwidth}@{}C{0.10\textwidth}@{}C{0.12\textwidth}@{}C{0.12\textwidth}@{}}

\caption{Descriptives for key study variables}
\label{tab:descriptives} \\

\hline
\rowcolor[HTML]{E8F1FA}
\textbf{} &
\textbf{Mean} &
\textbf{SD} &
\textbf{Min} &
\textbf{Max} & 
\textbf{Skewness} & 
\textbf{Kurtosis} \\
\hline
\endfirsthead

\multicolumn{7}{c}{\tablename~\thetable\ continued from previous page} \\
\hline
\rowcolor[HTML]{E8F1FA}
\textbf{} &
\textbf{Mean} &
\textbf{SD} &
\textbf{Min} &
\textbf{Max} & 
\textbf{Skewness} & 
\textbf{Kurtosis} \\
\hline
\endhead

\hline
\multicolumn{7}{r}{\textit{Continued on next page}} \\
\endfoot

\hline
\endlastfoot

\multicolumn{7}{L{0.98\textwidth}}{\textbf{Profile indicators}} \\
\hspace*{0.35cm} Positive attitudes towards AI & 5.69 & 0.99 & 2.59 & 7.00 & -0.64 & 0.38 \\

\hspace*{0.35cm} Negative attitudes towards AI & 3.11 & 1.55 & 1.00 & 7.00 & 0.41 & -0.74 \\

\hspace*{0.35cm} AI knowledge & 4.73 & 1.21 & 1.50 & 7.00 & -0.56 & 0.14 \\

\hspace*{0.35cm} LLM usage frequency & 4.36 & 2.11 & 0.00 & 7.00 & -0.72 & -0.54 \\

\hspace*{0.35cm} LLM usage satisfaction & 5.32 & 1.21 & 2.00 & 7.00 & -0.44 & -0.46 \\

\hspace*{0.35cm} Collaborative disposition & 3.22 & 0.48 & 1.78 & 4.00 & -0.31 & -0.19 \\

\multicolumn{7}{L{0.98\textwidth}}{\textbf{Collaboration-related variables}} \\
\hspace*{0.35cm} Collaboration outcome & 0.15 & 0.19 & -0.52 & 0.76 & -0.66 & 2.54 \\

\hspace*{0.35cm} Subjective collaboration experience & 6.48 & 0.53 & 4.76 & 7.00 & -0.91 & 0.39 \\

\hspace*{0.35cm} Perceived warmth of the partner & 6.08 & 0.89 & 3.15 & 7.00 & -0.98 & 0.58 \\

\hspace*{0.35cm} Trust in the partner & 5.78 & 0.85 & 2.97 & 7.00 & -0.85 & 0.95 \\

\hspace*{0.35cm} Perceived closeness with the partner & 0.43 & 0.31 & 0.00 & 0.99 & 0.30 & -1.07 \\

\end{longtable}

\vspace{-0.2cm}
\noindent
\begin{minipage}{0.96\textwidth}
\footnotesize
\textit{Note.} Descriptive statistics were calculated from the winsorised values used in the inferential analyses. Winsorisation was applied at the $\pm$ 3 \textit{SD} threshold within the final analytic sample (\textit{N} = 241).
\end{minipage}
}

\subsection{RQ1: Can distinct user profiles be identified based on AI-related orientation and collaborative disposition?}
\subsubsection{Profile solution selection}
In the default LPA parameterisation, indicator variances are constrained to be equal across profiles and local independence is assumed, such that the profile indicators are uncorrelated within profiles after accounting for profile membership \parencite{johnson_latent_2021}; both assumptions can be relaxed \parencite{vermunt_latent_2002}. Drawing on \textcite{johnson_latent_2021} and \textcite{pastor_latent_2007}, this study assessed four model specifications by constraining or relaxing the variance and covariance assumptions. In the profile-invariant diagonal model specification (Model A), variances were constrained to be equal across profiles and within-profile covariances fixed to zero. In the profile-varying diagonal specification (Model B), variances varied across profiles while covariances remained fixed to zero. In the profile-invariant unrestricted specification (Model C), variances and covariances were estimated but constrained to be equal across profiles. In the profile-varying unrestricted specification (Model D), variances and covariances varied across profiles.

Given the absence of comparable prior LPA evidence on the expected number of profiles, one- to six-profile solutions were tested across model specifications. This range allowed sufficient exploration of user heterogeneity while avoiding excessive complexity relative to the current sample size. Final profile selection considered statistical criteria, parsimony, and substantive interpretability \parencite{goller_primer_2022}. Model fit was assessed using the Akaike information criterion (AIC) \parencite{akaike_new_1974}, Bayesian information criterion (BIC) \parencite{schwarz_estimating_1978}, and sample size-adjusted BIC (SABIC) \parencite{sclove_application_1987} based on the log likelihood (LL) of the models, with lower values indicating better fit. Bootstrap Likelihood Ratio Test (BLRT) \parencite{mclachlan_finite_2000} assessed the relative fit between \textit{k} profile and \textit{k}-1 profile models. Entropy indexed classification certainty, with values closer to 1 indicating clearer profile separation; a threshold of 0.70 was applied \parencite{zhou_person-oriented_2025,reinecke_longitudinal_2006}. Moreover, the smallest profile size was checked, and solutions containing profiles representing less than 5\% of the sample were excluded to avoid potentially unstable profiles \parencite{nylund-gibson_ten_2018}. Finally, parsimonious profile solutions were prioritised and visually inspected for profile interpretability and distinguishability \parencite{goller_primer_2022}. Model statistics for all four LPA specifications across one- to six-profile solutions are reported in Table \ref{tab:model_statistics}. 

Candidate solutions were initially identified within each model configuration based on model fit indices and entropy. This process identified the six-profile solution in Model A (A--6), the three-profile solution in Model B (B--3), the four-profile solution in Model C (C--4), and the three-profile solution in Model D (D--3). Visual inspection indicated that, in both B--3 and D--3, a small profile was characterised by the most favourable AI-related orientation and strongest collaborative disposition (11.62\% and 12.03\%, respectively). The remaining participants were distributed across two larger profiles, which differed primarily in their overall levels across the six indicators, rather than in their relative configurations. Given their similar profile structures, B--3 was preferred over D--3 due to its lower BIC, higher entropy, and greater parsimony. A--6 and C--4 were excluded, as their smallest profiles fell below the pre-specified 5\% minimum profile-size criterion. Alternative solutions within Models A and C were also examined. Notably, A--4 and A--5 displayed adequate model fit indices and entropy, while these criteria numerically favoured A--5. However, visual inspection indicated that A--4 yielded four substantively interpretable profiles with more balanced profile sizes and a parsimonious yet meaningful differentiation across AI-related orientation and collaborative disposition.

Therefore, the final selection involved B--3 and A--4 (see Supplementary Figure S1 for comparison). B--3 demonstrated better statistical performance, but its two larger profiles differed primarily in their overall levels across the six indicators. In contrast, A--4 captured more distinct configurations of user characteristics, particularly among participants with intermediate levels across the indicators. Given the study's aim of identifying meaningful multidimensional configurations of AI-related orientation and collaborative disposition, A--4 was considered more substantively informative despite its less favourable statistical indices relative to B--3. This decision follows methodological recommendations to prioritise substantive interpretability over statistical fit when a statistically less favourable solution provides more informative profiles \parencite{sinha_practitioners_2021}. Accordingly, A--4 was selected for subsequent analyses.

{\small
\renewcommand{\arraystretch}{1.18}
\setlength{\tabcolsep}{0pt}
\setlength{\LTleft}{-0.03\textwidth}
\setlength{\LTright}{-0.03\textwidth}

\begin{longtable}{@{}C{0.17\textwidth}C{0.075\textwidth}C{0.065\textwidth}C{0.095\textwidth}C{0.095\textwidth}C{0.095\textwidth}C{0.095\textwidth}C{0.095\textwidth}C{0.095\textwidth}C{0.095\textwidth}C{0.085\textwidth}@{}}

\caption{Model statistics for four LPA specifications across one- to six-profile solutions}
\label{tab:model_statistics} \\

\hline
\rowcolor[HTML]{E8F1FA}
\textbf{Model} &
\textbf{Profile} &
\textbf{Npar} &
\textbf{LL} &
\textbf{AIC} &
\textbf{BIC} &
\textbf{SABIC} &
\textbf{BLRT} &
\textbf{BLRT\_\textit{p}} &
\textbf{Entropy} &
\textbf{\% small} \\
\hline
\endfirsthead

\multicolumn{11}{c}{\tablename~\thetable\ continued from previous page} \\
\hline
\rowcolor[HTML]{E8F1FA}
\textbf{Model} &
\textbf{Profile} &
\textbf{Npar} &
\textbf{LL} &
\textbf{AIC} &
\textbf{BIC} &
\textbf{SABIC} &
\textbf{BLRT} &
\textbf{BLRT\_\textit{p}} &
\textbf{Entropy} &
\textbf{\% small} \\
\hline
\endhead

\hline
\multicolumn{11}{r}{\textit{Continued on next page}} \\
\endfoot

\hline
\endlastfoot

\multirow[t]{6}{=}{\centering Profile-invariant diagonal: \\ \textit{equal variances,} \\ \textit{zero covariances} (Model A)\par}
& 1 & 12 & -2048.78 & 4121.56 & 4163.38 & 4125.34 & -- & -- & -- & -- \\
& 2 & 19 & -1889.68 & 3817.35 & 3883.56 & 3823.34 & 318.20 & 0.010 & 0.80 & 0.38 \\
& 3 & 26 & -1834.08 & 3720.16 & 3810.76 & 3728.35 & 111.19 & 0.010 & 0.82 & 0.17 \\
& 4 & 33 & -1821.05 & 3708.09 & 3823.09 & 3718.49 & 26.07 & 0.030 & 0.75 & 0.15 \\
& 5 & 40 & -1801.68 & 3683.37 & 3822.76 & 3695.97 & 38.73 & 0.010 & 0.78 & 0.10 \\
& 6 & 47 & -1783.75 & 3661.51 & 3825.29 & 3676.31 & 35.86 & 0.010 & 0.81 & 0.03 \\

\hline

\multirow[t]{6}{=}{\centering Profile-varying diagonal: \\ \textit{varying variances}, \\ \textit {zero covariances} (Model B)\par}
& 1 & 12 & -2048.78 & 4121.56 & 4163.38 & 4125.34 & -- & -- & -- & -- \\
& 2 & 25 & -1861.83 & 3773.65 & 3860.77 & 3781.53 & 373.90 & 0.010 & 0.82 & 0.49 \\
& 3 & 38 & -1767.38 & 3610.77 & 3743.19 & 3622.74 & 188.88 & 0.010 & 0.88 & 0.12 \\
& 4 & -- & -- & -- & -- & -- & -- & -- & -- & -- \\
& 5 & -- & -- & -- & -- & -- & -- & -- & -- & -- \\
& 6 & -- & -- & -- & -- & -- & -- & -- & -- & -- \\

\hline

\multirow[t]{6}{=}{\centering Profile-invariant unrestricted: \\ \textit{equal variances}, \\ \textit{equal covariances} (Model C)\par}
& 1 & 27 & -1821.91 & 3697.83 & 3791.92 & 3706.33 & -- & -- & -- & -- \\
& 2 & 34 & -1788.40 & 3644.80 & 3763.29 & 3655.51 & 67.03 & 0.010 & 0.88 & 0.24 \\
& 3 & 41 & -1783.56 & 3649.11 & 3791.99 & 3662.03 & 9.69 & 0.347 & 0.89 & 0.04 \\
& 4	& 48 & -1768.75 & 3633.50 & 3800.77 & 3648.62 & 29.61 & 0.010 & 0.88 & 0.04 \\
& 5 & 55 & -1778.72 & 3667.44 & 3859.10 & 3684.77 & -19.94 & 0.911 & 0.55 & 0.12 \\
& 6 & 62 & -1759.10 & 3642.20 & 3858.25 & 3661.73 & 39.24 & 0.010 & 0.67 & 0.03 \\

\hline

\multirow[t]{6}{=}{\centering Profile-varying unrestricted: \\ \textit{varying variances}, \\ \textit{varying covariances} (Model D)\par}
& 1 & 27 & -1821.91 & 3697.83 & 3791.92 & 3706.33 & -- & -- & -- & -- \\
& 2 & 55 & -1752.79 & 3615.58 & 3807.25 & 3632.91 & 138.25 & 0.010 & 0.70 & 0.49 \\
& 3	& 83 & -1695.84 & 3557.68 & 3846.92	& 3583.83 & 113.90 & 0.010 & 0.83 & 0.12 \\
& 4 & -- & -- & -- & -- & -- & -- & -- & -- & -- \\
& 5 & -- & -- & -- & -- & -- & -- & -- & -- & -- \\
& 6 & -- & -- & -- & -- & -- & -- & -- & -- & -- \\

\end{longtable}

\vspace{-0.2cm}
\noindent\makebox[\textwidth][c]{%
\begin{minipage}{1.04\textwidth}
\footnotesize
\textit{Note.} For Models B and D, the four- to six-profile solutions could not be estimated because the models failed to converge. These solutions were therefore excluded from consideration, and model selection was based only on admissible solutions. C--5 produced a lower LL than C--4 and a negative BLRT. No convergence or optimisation-related warnings were reported by the R package \textit{tidyLPA} with the \textit{mclust} backend, though a local optimum cannot be ruled out. A similar likelihood pattern has been reported in previous research \parencite{conley_using_2024}. LPA, latent profile analysis; Npar, number of free parameters; LL, log likelihood; AIC, Akaike information criterion; BIC, Bayesian information criterion; SABIC, sample size-adjusted BIC; BLRT, bootstrapped likelihood ratio test; BLRT\_\textit{p}, \textit{p}-value of the BLRT; \% small, percentage of participants in the smallest profile.
\end{minipage}%
}
}

\subsubsection{Profile characterisation}
\begin{figure}[H]
    \centering
    \includegraphics[width=0.95\textwidth]{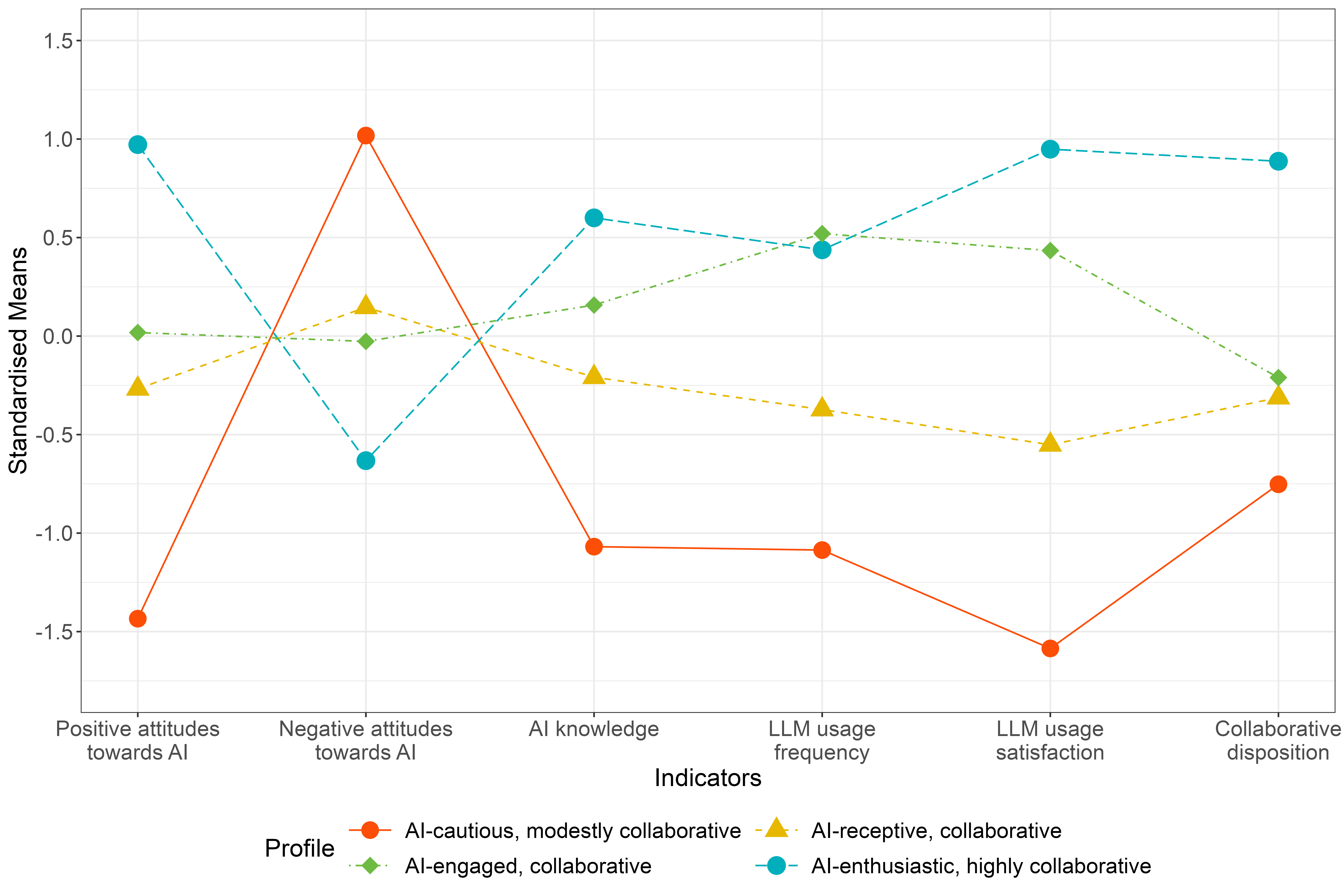}
    \captionsetup{font=footnotesize, width=0.90\textwidth}
    \caption[Standardised means of the six profile indicators for the four profiles]{Standardised means of the six profile indicators for the four profiles. Points and connecting lines illustrate how the profiles differ across positive attitudes towards AI, negative attitudes towards AI, AI knowledge, LLM usage frequency, LLM usage satisfaction, and collaborative disposition, with higher values indicating higher levels of the respective indicator.}
    \label{fig:profile}
\end{figure}

As shown in Figure \ref{fig:profile}, the smallest profile comprised participants with the most cautious AI-related orientation and a modest collaborative disposition (14.94\% of the sample; \textit{n} = 36). Compared with the other three profiles, this subgroup reported the lowest positive attitudes towards AI and highest negative attitudes towards AI, alongside the lowest AI knowledge, LLM usage frequency and satisfaction, and collaborative disposition. Accordingly, this profile was labelled as \textit{AI-cautious, modestly collaborative}. 

In contrast, another profile showed the most favourable AI-related orientation and the strongest collaborative disposition, and was thus labelled as \textit{AI-enthusiastic, highly collaborative} (29.05\% of the sample; \textit{n} = 70). This subgroup reported the highest positive attitudes towards AI, AI knowledge, LLM usage satisfaction, and collaborative disposition, together with the lowest negative attitudes towards AI. They also reported high, though not the highest, LLM usage frequency. 

A third profile, labelled as \textit{AI-engaged, collaborative}, comprised 26.97\% of the sample (\textit{n} = 65) and showed the descriptively highest LLM usage frequency. This subgroup showed a generally favourable AI-related orientation and moderately high collaborative disposition. They expressed favourable, though not strongly enthusiastic, attitudes towards AI, as well as moderately high AI knowledge, LLM usage satisfaction, and collaborative disposition. 

The remaining profile, labelled as \textit{AI-receptive, collaborative}, comprised 29.05\% of the sample (\textit{n} = 70). This subgroup reported broadly similar favourable attitudes towards AI and collaborative disposition to the \textit{AI-engaged, collaborative} profile, but was distinguished by lower AI knowledge, LLM usage frequency, and satisfaction.

To further characterise these profiles, GLMs and chi-square tests examined the effects of profile membership on Big Five personality traits and demographic variables. Results showed that profile membership was significantly associated with several personality traits: extraversion, \textit{F}(3, 237) = 5.17, \textit{p} = 0.002, $p_{BH}$ = 0.003, $\eta^2_p$ = 0.061; agreeableness, \textit{F}(3, 237) = 11.64, \textit{p} < 0.001, $p_{BH}$ < 0.001, $\eta^2_p$ = 0.128; conscientiousness, \textit{F}(3, 237) = 21.69, \textit{p} < 0.001, $p_{BH}$ < 0.001, $\eta^2_p$ = 0.215; and neuroticism, \textit{F}(3, 237) = 20.44, \textit{p} < 0.001, $p_{BH}$ < 0.001, $\eta^2_p$ = 0.206. The association with openness was not significant, \textit{F}(3, 237) = 1.39, \textit{p} = 0.245, $p_{BH}$ = 0.245. 

BH-corrected pairwise comparisons (Supplementary Table 2) showed that the \textit{AI-enthusiastic, highly collaborative} profile scored significantly higher on extraversion than the \textit{AI-receptive, collaborative} and \textit{AI-cautious, modestly collaborative} profiles. No other extraversion differences were significant. For agreeableness and conscientiousness, the \textit{AI-enthusiastic, highly collaborative} profile scored significantly higher than the other three profiles. Both the \textit{AI-receptive, collaborative} and \textit{AI-engaged, collaborative} profiles scored significantly higher than the \textit{AI-cautious, modestly collaborative} profile, while not significantly differing from each other. For neuroticism, the \textit{AI-enthusiastic, highly collaborative} profile scored significantly lower than the other three profiles, and the \textit{AI-engaged, collaborative} profile scored significantly lower than the \textit{AI-cautious, modestly collaborative} profile. No other neuroticism differences were significant.

In addition, profile membership was significantly associated with ethnicity, $\chi^2(3)$ = 33.38, \textit{p} < 0.001, $p_{BH}$ < 0.001, Cramer's $V$ = 0.372; and country of residence, $\chi^2(3)$ = 39.83, \textit{p} < 0.001, $p_{BH}$ < 0.001, Cramer's $V$ = 0.407. Profile membership was not significantly associated with age, \textit{F}(3, 237) = 0.21, \textit{p} = 0.891, $p_{BH}$ = 0.891; or sex, $\chi^2(3)$ = 5.77, \textit{p} = 0.123, $p_{BH}$ = 0.165.

BH-corrected pairwise comparisons (Supplementary Table 3) showed that the \textit{AI-enthusiastic, highly collaborative} profile contained the highest proportion of participants who self-identified as non-White and participants who resided in non-WEIRD countries, whereas the \textit{AI-cautious, modestly collaborative} profile contained the lowest proportions. The \textit{AI-receptive, collaborative} and \textit{AI-engaged, collaborative} profiles showed intermediate proportions and did not significantly differ from each other.

Taken together, these results suggest that the identified profiles were associated with broader dispositional and demographic characteristics, though these variables did not define the profiles.

\subsection{RQ2: Are user profiles associated with collaboration outcome, subjective collaboration experience, and perceptions of the partner, and do these associations vary by partner identity?}

\begin{figure}[t]
    \centering
    \includegraphics[width=0.95\textwidth]{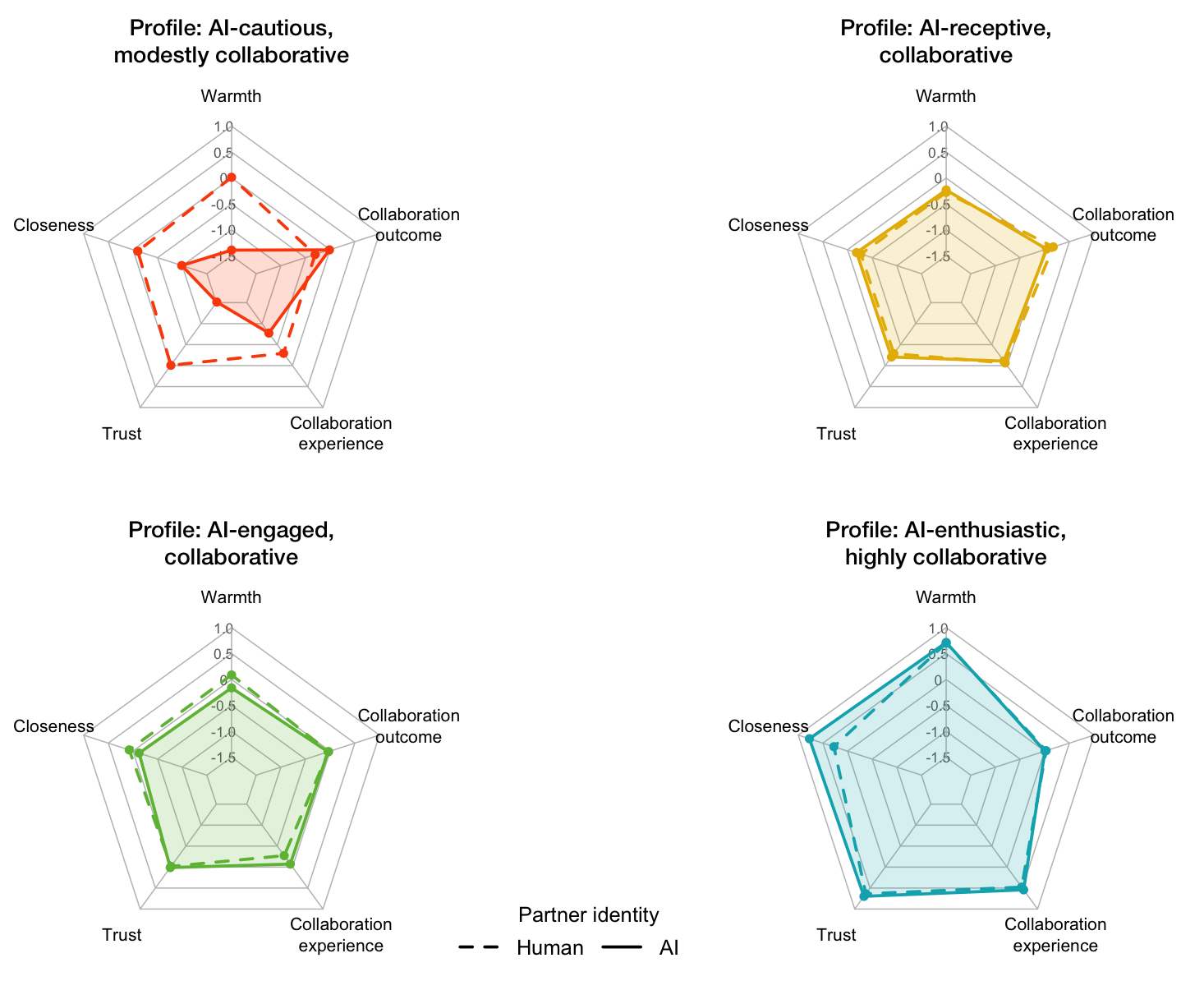}
    \captionsetup{font=footnotesize, width=0.90\textwidth}
    \caption[Radar charts of standardised means for the collaboration-related variables across the four profiles]{Radar charts of standardised means for the collaboration-related variables across the four profiles. Collaboration-related variables included collaboration outcome, subjective collaboration experience, perceived warmth of the partner, trust in the partner, and perceived closeness with the partner.}
    \label{fig:radar}
\end{figure}

To assess whether the results for \textbf{RQ2} were robust to these dispositional and demographic differences, the analyses were repeated with extraversion, agreeableness, conscientiousness, neuroticism, ethnicity, and country of residence included as covariates. These adjusted analyses yielded consistent results (Supplementary Section S5). For brevity, the unadjusted results are reported below. Figure \ref{fig:radar} provides an overview of profile differences across all collaboration-related variables.

\subsubsection{Collaboration outcome}
A GLM examined the effects of profile membership, partner identity (AI vs. human), and their interaction on collaboration outcome. Results showed that the interaction between profile membership and partner identity was not significant, \textit{F}(3, 232) = 0.59, \textit{p} = 0.625. The main effects of profile membership, \textit{F}(3, 232) = 0.87, \textit{p} = 0.457, and partner identity, \textit{F}(1, 232) = 0.06, \textit{p} = 0.806, were also not significant.

\subsubsection{Subjective collaboration experience}
A GLM examined the effects of profile membership, partner identity (AI vs. human), and their interaction on subjective collaboration experience. Results showed that the interaction between profile membership and partner identity was not significant, \textit{F}(3, 233) = 0.68, \textit{p} = 0.563, nor was the main effect of partner identity, \textit{F}(1, 233) = 0.21, \textit{p} = 0.649. The main effect of profile membership was significant, \textit{F}(3, 233) = 12.43, \textit{p} < 0.001, $\eta^2_p$ = 0.138.

BH-corrected pairwise comparisons (Supplementary Table 4) showed that the \textit{AI-enthusiastic, highly collaborative} profile reported significantly higher subjective collaboration experience than the \textit{AI-engaged, collaborative}, \textit{AI-receptive, collaborative}, and \textit{AI-cautious, modestly collaborative} profiles. No significant differences were found among the remaining three profiles.

\subsubsection{Perceptions of the partner}
A multivariate GLM examined the effects of profile membership, partner identity (AI vs. human), and their interaction on perception variables: perceived warmth of the partner, trust in the partner, and perceived closeness with the partner. Results showed that the interaction between profile membership and partner identity was significant, Pillai's trace = 0.144, \textit{F}(9, 699) = 3.92, \textit{p} < 0.001. The main effects of profile membership, Pillai's trace = 0.315, \textit{F}(9, 699) = 9.10, \textit{p} < 0.001, and partner identity, Pillai's trace = 0.052, \textit{F}(3, 231) = 4.23, \textit{p} = 0.006, were also significant.

\paragraph{Perceived warmth of the partner}
Follow-up univariate GLMs for perceived warmth showed that the interaction between profile membership and partner identity was significant, \textit{F}(3, 233) = 5.15, \textit{p} = 0.002, $p_{BH}$ = 0.002, $\eta^2_p$ = 0.062. The main effects of profile membership, \textit{F}(3, 233) = 31.04, \textit{p} < 0.001, $p_{BH}$ < 0.001, $\eta^2_p$ = 0.286, and partner identity, \textit{F}(1, 233) = 11.22, \textit{p} < 0.001, $p_{BH}$ = 0.003, $\eta^2_p$ = 0.046, were also significant.

Simple effects analyses showed that the effect of profile membership was significant in the AI and human conditions, \textit{F}(3, 233) = 29.36, \textit{p} < 0.001, $\eta^2_p$ = 0.274, and \textit{F}(3, 233) = 8.62, \textit{p} < 0.001, $\eta^2_p$ = 0.100, respectively. BH-corrected pairwise comparisons (Supplementary Table 5) showed that, in the AI condition, the \textit{AI-enthusiastic, highly collaborative} profile reported significantly higher perceived warmth of the partner than the other three profiles. The \textit{AI-engaged, collaborative} and \textit{AI-receptive, collaborative} profiles did not significantly differ from each other, but both reported significantly higher perceived warmth than the \textit{AI-cautious, modestly collaborative} profile. In the human condition, the \textit{AI-enthusiastic, highly collaborative} profile again reported significantly higher perceived warmth of the partner than the remaining three profiles, while these three profiles did not significantly differ from each other.

\paragraph{Trust in the partner}
Follow-up univariate GLMs for trust showed that the interaction between profile membership and partner identity was significant, \textit{F}(3, 233) = 6.64, \textit{p} < 0.001, $p_{BH}$ < 0.001, $\eta^2_p$ = 0.079. The main effects of profile membership, \textit{F}(3, 233) = 30.99, \textit{p} < 0.001, $p_{BH}$ < 0.001, $\eta^2_p$ = 0.285, and partner identity, \textit{F}(1, 233) = 8.37, \textit{p} = 0.004, $p_{BH}$ = 0.006, $\eta^2_p$ = 0.035, were also significant. 

Simple effects analyses showed that the effect of profile membership was significant in the AI and human conditions, \textit{F}(3, 233) = 24.11, \textit{p} < 0.001, $\eta^2_p$ = 0.237, and \textit{F}(3, 233) = 10.07, \textit{p} < 0.001, $\eta^2_p$ = 0.115, respectively. BH-corrected pairwise comparisons (Supplementary Table 5) showed a pattern similar to perceived warmth of the partner. In the AI condition, the \textit{AI-enthusiastic, highly collaborative} profile reported significantly higher trust in the partner than the other three profiles. The \textit{AI-engaged, collaborative} and \textit{AI-receptive, collaborative} profiles did not significantly differ from each other, but both reported significantly higher trust than the \textit{AI-cautious, modestly collaborative} profile. In the human condition, the \textit{AI-enthusiastic, highly collaborative} profile again reported significantly higher trust than the remaining three profiles, while these three profiles did not significantly differ from each other.

\paragraph{Perceived closeness with the partner}
Follow-up univariate GLM for perceived closeness showed that the interaction between profile membership and partner identity was significant, \textit{F}(3, 233) = 5.44, \textit{p} = 0.001, $p_{BH}$ = 0.002, $\eta^2_p$ = 0.066. The main effect of profile membership was also significant, \textit{F}(3, 233) = 12.78, \textit{p} < 0.001, $p_{BH}$ < 0.001, $\eta^2_p$ = 0.141. The main effect of partner identity was not significant, \textit{F}(1, 233) = 1.12, \textit{p} = 0.291, $p_{BH}$ = 0.291.

Simple effects analyses showed that the effect of profile membership was significant in the AI condition, \textit{F}(3, 233) = 32.41, \textit{p} < 0.001, $\eta^2_p$ = 0.294, but not in the human condition, \textit{F}(3, 233) = 1.54, \textit{p} = 0.204. BH-corrected pairwise comparisons (Supplementary Table 5) showed that, in the AI condition, the \textit{AI-enthusiastic, highly collaborative} profile reported significantly higher perceived closeness with the partner than the other three profiles. The \textit{AI-engaged, collaborative} and \textit{AI-receptive, collaborative} profiles did not significantly differ from each other, but both reported significantly higher perceived closeness than the \textit{AI-cautious, modestly collaborative} profile. Pairwise comparisons were not conducted for the human condition.

\section{Discussion}
\subsection{Four profiles of AI-related orientation and collaborative disposition}
LPA identified four latent profiles based on AI-related orientation and collaborative disposition: \textit{AI-cautious, modestly collaborative}; \textit{AI-receptive, collaborative}; \textit{AI-engaged, collaborative}; and \textit{AI-enthusiastic, highly collaborative}. The \textit{AI-cautious, modestly collaborative} profile was less prevalent (14.94\%) than the other three profiles (approximately 27\%--29\% each). This profile distribution is consistent with cross-national evidence of increasingly favourable public views of AI, although concern has also risen and perceptions vary substantially across countries \parencite{sajadieh_artificial_2026, maslej_artificial_2025, wang_public_2025}. However, the observed profile distribution may also be sample-specific, given the modest sample size and possible participant self-selection.

The identified profiles are broadly consistent with recent LPA work documenting heterogeneity in attitudes towards AI, with profiles ranging from sceptical to enthusiastic or from low to high acceptance \parencite{shum_perils_2024, wei_latent_2026, li_heterogeneity_2026}. This study extends that attitudinal work by incorporating indicators of AI familiarity and use---self-reported AI knowledge, LLM usage frequency, and LLM usage satisfaction---alongside collaborative disposition. The four profiles did not simply reflect a unidimensional low-to-high continuum \parencite{sinha_practitioners_2021}. In particular, the intermediate \textit{AI-receptive, collaborative} and \textit{AI-engaged, collaborative} profiles showed similar attitudes towards AI and collaborative disposition, but differed in AI knowledge, LLM usage frequency and satisfaction: the former reported lower knowledge, frequency, and satisfaction, whereas the latter reported higher levels across these indicators. This suggests that similar attitudes towards AI can co-exist with markedly different familiarity and usage experience, consistent with technology acceptance research showing only modest associations between attitudes and actual use behaviour \parencite{marikyan_technology_2026}.

At a broad level, a more favourable orientation towards AI tended to co-occur with a stronger general disposition towards collaboration, suggesting that both may form part of a broader positive and socially engaged disposition. Individuals inclined towards cooperation and social engagement may approach novel technologies with greater confidence and less apprehension, whereas more wary and less socially engaged individuals may adopt a more reserved stance towards AI. This interpretation is consistent with the observed personality differences. The \textit{AI-enthusiastic, highly collaborative} profile reported higher extraversion, agreeableness and conscientiousness, and lower neuroticism, while the \textit{AI-cautious, modestly collaborative} profile showed the opposite pattern. These findings add to the mixed evidence linking Big Five personality traits to attitudes, adoption, and use of AI technologies \parencite{amichai-hamburger_when_2026}. For example, one study found that extraversion and conscientiousness were indirectly associated with more positive attitudes towards AI through a general positive orientation, with neuroticism showing the opposite and openness no association \parencite{talik_mediating_2026}, whereas another study found openness to be the only associated trait \parencite{grassini_attitudes_2025}. Findings for agreeableness have likewise been inconsistent \parencite{stein_attitudes_2024, schepman_general_2023, talik_mediating_2026}.

Demographically, the \textit{AI-enthusiastic, highly collaborative} profile contained the highest proportions of non-White participants and participants residing in non-WEIRD countries, while the \textit{AI-cautious, modestly collaborative} profile contained the lowest. This pattern aligns with cross-national evidence of greater AI optimism and adoption in emerging than advanced economies \parencite{maslej_artificial_2025, sajadieh_artificial_2026, gillespie_trust_2025}. Findings from US and UK samples also showed that racial and ethnic minority groups often reported more positive views of AI, alongside greater concern about some high-stakes applications \parencite{haimson_ai_2025, modhvadia_how_2025}. Different backgrounds may expose individuals to different public narratives, opportunities, risks, and norms surrounding AI and technology, contributing to variation in attitudes and usage experiences. However, ethnicity and country of residence should be interpreted as contextual correlates rather than explanatory factors, particularly given their dichotomisation and overlap in the current sample. No significant profile differences emerged in age or sex, diverging from some evidence linking younger age and male sex to more favourable views of AI \parencite{wang_public_2025}.

Taken together, these findings provide a richer account of the identified profiles and situate their differences within broader dispositional and demographic characteristics. Sensitivity analyses adjusting for characteristics that differed across profiles yielded results consistent with the unadjusted analyses. Accordingly, the effects of profile membership and its interaction with partner identity on the collaboration-related variables were not solely attributable to these broader individual differences, supporting the substantive and theoretical relevance of the LPA-derived profiles.

\subsection{Profile differences emerged in collaboration experience but not outcome}
The main effects of profile membership and partner identity, and their interaction, were all non-significant for collaboration outcome. Participants' task performance improvement did not differ significantly between AI-disclosed and human-framed partners, aligning with meta-analytic evidence of comparable objective task performance in human--agent and human--human interactions \parencite{zhou_systematic_2026}. The non-significant interaction between profile membership and partner identity further suggests that this pattern was not confined to participants with particular combinations of AI-related orientation and collaborative disposition. The clearly defined shared objective of the Moon Survival Task and matched partner capabilities may have limited the extent to which variation in these user characteristics translated into performance differences. When the requirements for successful collaboration are specified and the partner provides useful task-relevant input irrespective of their identity, more favourable orientations towards AI or collaboration may confer little additional performance advantage. However, the outcome measure captured only pre--post performance improvement and may have missed profile-related variation emerging in more open-ended or evolving collaborative contexts. The non-significant findings should therefore not be taken to mean that user heterogeneity is irrelevant to the functional dimension of collaboration across all contexts. 

Subjective collaboration experience differed significantly by profile membership but not by partner identity, nor was there a significant interaction. The absence of an effect of partner identity aligns with meta-analytic evidence of comparable interaction experience in human--agent and human--human interactions \parencite{zhou_systematic_2026}. The \textit{AI-enthusiastic, highly collaborative} profile reported a more positive collaboration experience than the other three profiles, which did not significantly differ from one another. As this pattern held across partner identities, it appears to reflect a broader positive and socially engaged disposition rather than a specifically positive reaction to AI collaboration, potentially supporting greater comfort in collaboration or more positive appraisal of the experience. This interpretation is consistent with research linking agreeableness to greater satisfaction and more positive relationship-related processes in collaborative problem solving \parencite{jolic_marjanovic_big_2024}, and trait-level subjective well-being to more positive interpretations of social interactions \parencite{heintzelman_subjective_2019}. The remaining three profiles converged in their experience despite distinct profile configurations. The relatively high subjective collaboration experience reported across the sample may have produced a ceiling effect that limited differentiation. Nevertheless, these findings suggest that, across conditions, configurations of AI-related orientation and collaborative disposition contribute to differences in subjective collaboration experience.

The current findings reveal a dissociation between the functional and experiential dimensions of collaboration. Profile membership was not associated with how much participants improved their task performance, but it did differentiate how positively they experienced the collaboration. Similar dissociations have been reported in other human--agent research, where subjective evaluations of the interaction or partner varied without corresponding differences in objective task performance \parencite{mannem_exploring_2023, le_guillou_trusting_2023}. User heterogeneity may be more apparent in subjective responses to collaboration than in objective task outcomes, particularly when partner capabilities are matched and task requirements are specified.

\subsection{AI identity amplified profile differences in partner perceptions}
Profile membership interacted significantly with partner identity across perceived warmth, trust, and perceived closeness, with profile differences consistently more pronounced when the partner was identified as AI. In the AI condition, perceptions followed a clear gradient: the \textit{AI-enthusiastic, highly collaborative} profile was most positive, the \textit{AI-receptive, collaborative} and \textit{AI-engaged, collaborative} profiles were intermediate, and the \textit{AI-cautious, modestly collaborative} profile was least positive. In the human condition, these differences were attenuated. The \textit{AI-enthusiastic, highly collaborative} profile still reported greater warmth and trust, but the other three profiles did not differ significantly, and profile membership was not significantly associated with perceived closeness. Therefore, AI identity disclosure may function as a salient interpretive cue through which users' AI-related orientation and collaborative disposition shape evaluations of an otherwise capability-equivalent partner. This complements existing variable-centred research showing that the effects of AI identity disclosure vary according to users' attitudes towards AI or technology \parencite{schilke_transparency_2025, lim_effect_2024}.

The \textit{AI-receptive, collaborative} and \textit{AI-engaged, collaborative} profiles did not differ significantly in partner perceptions in either condition, despite differing meaningfully in AI knowledge, LLM usage frequency, and LLM usage satisfaction. This suggests that greater AI familiarity or more frequent and satisfying use did not necessarily yield more positive perceptions of an AI partner, consistent with studies reporting null or negative associations of familiarity or prior use with trust in AI in some contexts \parencite[e.g.,][]{hartvig_trust_2026, bezzaoui_explainable_2025, novozhilova_more_2024, kaplan_trust_2023}. Their shared pattern of attitudes towards AI and collaborative disposition may have shaped social-relational perceptions more strongly than differences in AI familiarity and use.

Consistent with findings of subjective collaboration experience, the \textit{AI-enthusiastic, highly collaborative} profile reported more positive partner perceptions not only in the AI condition but also, to a lesser extent, in the human condition. This again suggests the presence of a broader positive and socially engaged disposition that underpins a greater readiness to engage collaboratively and form positive social impressions across conditions. Nevertheless, the substantially larger effect sizes in the AI condition suggest that favourable AI-related orientation played an additional role in shaping partner perceptions beyond this broader dispositional positivity.

Unlike warmth and trust, the \textit{AI-enthusiastic, highly collaborative} profile did not report greater perceived closeness than the other three profiles in the human condition. One explanation is that evaluating a partner as warm or trustworthy does not necessarily imply greater relational connection or self--partner overlap, particularly after a single-session, task-oriented interaction with an unfamiliar partner. Human--human interaction research shows that closeness between strangers can develop within a brief interaction through reciprocal self-disclosure and other relationship-building activities \parencite{aron_experimental_1997, sprecher_closeness_2021}, for which the current collaboration task offered limited opportunities. When the partner was identified as AI, perceived closeness may additionally have depended on willingness to extend psychological connection across the human--AI categorical boundary. Recent work showing weaker identification with teams containing an AI teammate than with all-human teams suggests potential difficulty crossing this boundary \parencite{rieth_unveiling_2026}. More cautious participants may have maintained a stronger boundary from the AI partner, whereas those with more favourable AI-related orientation and stronger collaborative disposition may have been more open to cross-boundary connection.

Overall, these findings support a person-centred account in which the social-relational dimension of collaboration depends on both partner identity and the configuration of individual characteristics that users bring to the interaction. AI identity amplified profile differences that were less pronounced when the same collaborative partner was framed as human.

\subsection{Limitations}
These findings should be interpreted in light of the study's limitations. First, the sample size was modest (\textit{N} = 241), so profile selection weighted parsimony and substantive interpretability alongside statistical criteria. The four-profile solution should be viewed as a parsimonious and interpretable representation of the current sample, rather than as a definitive taxonomy or universally valid classification. The sample size also constrained cross-profile comparisons and profile-by-partner-identity interactions, particularly because the \textit{AI-cautious, modestly collaborative} profile was relatively small (\textit{n} = 36). Although this exceeded the recommended 20--30 observations per subgroup under sufficient separation in simulation research \parencite{dalmaijer_statistical_2022}, splitting the profile across AI and human conditions may have limited power to detect smaller between-profile differences within each condition. Future research with larger samples is needed to provide greater statistical power for cross-profile comparisons and profile-by-partner-identity interactions.

Second, the recruitment approach may have introduced sampling bias. Participation was self-selected and limited to individuals with at least a high-school diploma or equivalent, potentially yielding a sample with greater collaborative willingness and AI familiarity than the wider population. Associations of profile membership with ethnicity and country of residence also suggest that profile prevalence may vary across populations, highlighting the need for future research with more representative samples across diverse socio-cultural contexts. In addition, the exclusion of participants who failed the manipulation check may have introduced selection bias. A sensitivity analysis including these participants (\textit{N} = 289) yielded a broadly similar four-profile solution, although the two intermediate profiles exhibited differences, particularly the \textit{AI-receptive, collaborative} profile, which was not clearly reproduced. Potential explanations for these differences are discussed in Supplementary Section S7, alongside the need for future research to examine the stability and prevalence of the identified profiles in independent samples.

Third, profile indicators were measured at a single time point, precluding assessment of potential profile transitions as users gain further experience with AI. Longitudinal designs using latent transition analysis \parencite{nylund-gibson_ten_2023} are needed to explore the antecedents and consequences of potential transitions. In addition, LLM usage satisfaction scores were imputed for participants (9.54\%) who had not used LLMs in the past month and were thus not asked about satisfaction. Because the satisfaction item referred to LLM use generally rather than specifically to use in the past month, the construct remained conceptually applicable to these participants despite the survey routing. Although imputation allowed these participants to be retained in the analysis, it may have introduced some uncertainty into profile estimation. Nevertheless, sensitivity analysis excluding participants with imputed satisfaction scores (\textit{N} = 218) reproduced the four-profile structure and supported the primary findings, suggesting that the results were relatively robust to missing data treatment (Supplementary Section S8). 

Fourth, the absence of significant profile differences in collaboration outcome should be interpreted in the context of the Moon Survival Task, a single-session, scenario-based decision-making exercise that encouraged but did not require full consensus. Although users differing in AI-related orientation and collaborative disposition may derive similar benefits from collaboration regardless of partner identity, this experimental task did not fully capture the complexity of real-world collaboration. Profile differences may become more pronounced in contexts involving prolonged interdependence, evolving or asymmetric roles, ambiguous goals, or highly consequential decisions. Further work should examine whether these findings generalise to more complex and ecologically diverse collaborative settings.

\subsection{Implications}
Despite these limitations, the findings have several theoretical implications. This study invites integration of person-centred theorising into established accounts of human--agent interaction. For example, the Technology Acceptance Model posits that perceived usefulness and perceived ease of use influence behavioural intention, which in turn predicts actual usage \parencite{davis_user_1989}. The three-layer model of trust in automation explains trust through the interplay of dispositional, situational, and learned factors \parencite{hoff_trust_2015}. Although these accounts recognise individual differences, user-related factors are typically treated as separate antecedents, moderators, or additive influences \parencite{dang_unveiling_2026, kelly_what_2023}. The current findings suggest refining these accounts by considering how multiple user characteristics combine within individuals to form configurations that shape responses to AI. The four identified profiles reveal that attitudes towards AI, AI knowledge, LLM usage frequency and satisfaction, and collaborative disposition cannot be reduced to a single low-to-high continuum. Notably, the \textit{AI-receptive, collaborative} and \textit{AI-engaged, collaborative} profiles showed similar AI attitudes and collaborative disposition but differed in AI knowledge and LLM usage experience. Person-centred theorising can therefore complement variable-centred models by treating configurations of user characteristics as theoretical units. From this perspective, similar levels of technology acceptance or trust may arise from different configurations of attitudes, knowledge, experience, and broader dispositions, which may manifest differently across outcomes and interaction contexts.

Because latent profile membership is probabilistic rather than indicative of fixed user types \parencite{spurk_latent_2020}, questions may arise about whether the profiles possess sufficient coherence and continuity to serve as meaningful theoretical constructs. Their substantive distinguishability and associations across dimensions of collaboration support their psychological coherence and theoretical relevance. The profiles were also associated with relatively stable Big Five personality traits while not being reducible to personality, suggesting that they may be partly anchored in more enduring dispositional tendencies. However, the profiles are not immutable, as attitudes, knowledge, and usage experience can change over time. Thus, user heterogeneity may lie between rigid typologies and situational variation: configurations retain continuity through stable dispositions while also evolving as users gain experience and as technological and social contexts change.

This study further suggests that user heterogeneity in human--agent interaction should be situated within socio-cultural contexts. Associations of profile membership with ethnicity and country of residence indicate that profile distributions may vary across socio-cultural contexts. Differences in access to AI services, uncertainty avoidance, institutional trust, and society-specific discourse around AI may help shape the characteristics that users bring to interactions with artificial agents \parencite{wilczek_government_2025, capraro_impact_2024, zeng_studying_2026, wang_public_2025}. Yet theoretical accounts of human--agent interaction have largely been developed and validated in WEIRD populations, while much non-Western evidence remains concentrated in East Asia \parencite{peters_cultural_2024, linxen_how_2021, lim_social_2021}, warranting closer scrutiny of their scope conditions. Moreover, the observed demographic associations reflect group-level distributional tendencies rather than individual-level determinants. These findings motivate integration of person-centred and cross-cultural perspectives that recognises both distinct configurations of user characteristics and the socio-cultural contexts that may partly shape their formation, distribution, and expression. 

This study also has implications for the design of AI collaborators. Neither profile membership nor its interaction with partner identity was significantly associated with collaboration outcome. However, profile membership was associated with subjective collaboration experience and with partner perceptions, especially when the partner was identified as AI. These findings suggest the potential of profile-based personalisation, in which the AI collaborator preserves a common functional core while adapting its interactional layer to different profile configurations. For example, users resembling the \textit{AI-enthusiastic, highly collaborative} profile may respond well to an AI collaborator that adopts richer, more agentic, and relationally expressive interaction styles, whereas those resembling the \textit{AI-cautious, modestly collaborative} profile may benefit from transparent AI identity disclosure, clear role expectations, and guided onboarding. The two intermediate profiles also suggest different needs regarding task efficiency and familiarity with AI, though their stability warrants particular caution. These proposed adaptations remain design hypotheses requiring further evaluation.

Profile-based personalisation offers a middle ground between one-size-fits-all design, which is simpler and less costly but overlooks user heterogeneity \parencite{guan_survey_2025}, and individualised personalisation, which may better address individual needs but is technically complex, costly, data-intensive, and ethically risky \parencite{zhang_personalization_2024, kirk_benefits_2024}. User profiles may offer a scalable and more ethically manageable pathway to personalisation. Profile-informed adaptations should remain transparent and subject to user control: users should know how their experience is being personalised and be able to adjust or override profile-based defaults. Profiles should not be treated as fixed user types, which could misrepresent individuals and undermine autonomy, nor should personalisation be used manipulatively to increase engagement or compliance. A further ethical consideration is the risk of profile stigmatisation \parencite{andalibi_conceptualizing_2023}. Labels like \textit{AI-cautious, modestly collaborative}, while analytically useful in research contexts, may feel evaluative or discouraging if presented directly to users. Where profiles or profile-informed adaptations are explained to end users, the language used should be neutral and empowering, without preferring one profile over another.

Furthermore, this study highlights socio-cultural sensitivity as a first-order consideration in the design of AI collaborators rather than a localisation afterthought applied to systems built around WEIRD-centric defaults \parencite{gosetti_data-driven_2026, ge_how_2024}. Importantly, the observed associations of profile membership with ethnicity and country of residence reflect group-level distributional tendencies rather than individual-level determinants. Inferring a user's profile from demographics---for example, assuming that users from non-WEIRD countries will be more AI-enthusiastic---would be both statistically inappropriate and ethically problematic. Instead, socio-cultural background should inform the range of interaction options available and accessible to users from different backgrounds. Designers may employ culturally embedded participatory design to understand variations in the interactional expectations and institutional trust that users bring to AI collaboration.

Overall, these design considerations point towards an overarching imperative for the inclusive design of AI collaborators. User heterogeneity should be treated as a design input rather than as a nuisance to be averaged away if such systems are to serve diverse users. Evaluation should likewise move beyond average performance and satisfaction metrics to assess whether particular design choices disproportionately disadvantage specific user profiles. Incorporating equity-oriented evaluation would help identify disparities concealed by aggregate results \parencite{barocas_designing_2021} and support democratising the benefits of AI collaboration for diverse users across the socio-cultural contexts in which these systems will be deployed.

\section{Conclusion}
This study adopted a person-centred approach to examine user heterogeneity in human–agent collaboration. Participants collaborated with an LLM-powered chatbot, presented either as a transparently disclosed AI partner or as a purported human partner, in the NASA Moon Survival Task. Four latent profiles were identified based on AI-related orientation and collaborative disposition: \textit{AI-cautious, modestly collaborative}; \textit{AI-receptive, collaborative}; \textit{AI-engaged, collaborative}; \textit{AI-enthusiastic, highly collaborative}. Profile differences were not significant in the objective collaboration outcome but were significant in subjective collaboration experience, with the \textit{AI-enthusiastic, highly collaborative} profile reporting more positive experiences regardless of partner identity. Greater profile differences were observed in partner perceptions, with differences in perceived warmth, trust, and closeness amplified when the partner was identified as AI (vs. human). These profiles were also associated with broader dispositional and demographic characteristics that were not used for profile identification, and the findings remained consistent after adjusting for these characteristics. These findings suggest the potential for profile-based personalisation of AI collaborators, with a common functional core and interactional features adapted to different user profiles. Overall, this study highlights the importance of accounting for user heterogeneity in human–agent interaction research and design.

\section*{Acknowledgements}
The authors thank all participants recruited through Prolific for their time and effort in participating in this study. Participant compensation was supported by the Dyson School of Design Engineering, Imperial College London. The API costs associated with running the chatbots using \textit{gpt-5-chat-latest} were covered by credits awarded through the OpenAI Researcher Access Program. The chatbot backend was hosted on Google Cloud using credits awarded through the Google Cloud Research Credits Program. These sources of support played no role in the study design, data collection, analysis, interpretation, or manuscript writing.

\section*{Declaration of competing interest}
The authors declare no competing interests.

\section*{Data and code availability}
The supplementary material (including the system prompts used to configure the LLM-powered chatbots), chatbot implementation code, and data analysis code are available on Figshare: \url{https://figshare.com/s/b429691052c492bc8c2a}. The full study dataset is not currently publicly available, as further analyses using these data are ongoing. Once all planned analyses have been completed, an anonymised version of the dataset will be made publicly available in accordance with institutional ethics approval and participants' informed consent.

\section*{Declaration of generative AI use}
During the preparation of this work, ChatGPT (OpenAI, \url{https://chatgpt.com}) was used by the first author during chatbot development to assist with code development and debugging. All code was reviewed by two computer scientists (co-authors of this study), and the system was stress-tested before deployment. The authors take full responsibility for the system implementation.

\printbibliography

\end{document}